\documentclass[11pt,a4paper]{article}

\usepackage[T1]{fontenc}
\usepackage[british]{babel}
\usepackage[lining,proportional,scaled=1.04]{ebgaramond}
\usepackage[textmd,scale=0.85]{plex-mono}
\usepackage{microtype}
\usepackage[a4paper,margin=25mm]{geometry}
\usepackage{xcolor}
\usepackage{titlesec}
\usepackage{authblk}
\usepackage{orcidlink}
\usepackage{csquotes}
\usepackage[backend=biber,style=ext-authoryear,sorting=nyt,autocite=inline,
  maxbibnames=999,minbibnames=999,maxcitenames=2,mincitenames=1,giveninits=true,
  uniquename=false,uniquelist=false,dashed=false,articlein=false,
  doi=true,url=false,isbn=false,eprint=false]{biblatex}
\definecolor{linkred}{rgb}{0.48,0.12,0.10}
\usepackage{hyperref}
\hypersetup{colorlinks=true,allcolors=linkred}

\DeclareNameAlias{sortname}{family-given}
\DeclareDelimFormat{nameyeardelim}{\addcomma\space}
\DeclareFieldFormat[article,misc]{title}{#1}
\DeclareFieldFormat[article]{number}{\mkbibparens{#1}}

\DeclareFieldFormat{pages}{#1}
\DeclareFieldFormat{doi}{\url{https://doi.org/#1}}
\DeclareFieldFormat{citehyperref}{\DeclareFieldAlias{bibhyperref}{noformat}\bibhyperref{#1}}
\savebibmacro{cite}
\renewbibmacro*{cite}{\printtext[citehyperref]{\restorebibmacro{cite}\usebibmacro{cite}}}

\newcommand{\runin}[1]{{\fontseries{medium}\itshape #1}}

\newcommand{\sectiontitle}[1]{\textls[70]{\scshape\MakeLowercase{#1}}}
\titleformat{\section}{\normalfont\large\raggedright}{\thesection}{0.9em}{\sectiontitle}
\titleformat{\subsection}{\normalfont\raggedright}{\thesubsection}{0.8em}{}

\addto\captionsbritish{}
\title{SPM 26: Advances in neuroimaging analysis\\ and computational modelling}

\author[1]{\mbox{Pranay S. Yadav\,\orcidlink{0000-0003-4692-6506}}}
\author[1]{\mbox{Nicholas A. Alexander\,\orcidlink{0000-0001-5161-684X}}}
\author[1]{\mbox{John Ashburner\,\orcidlink{0000-0001-7605-2518}}}
\author[2]{\mbox{Yaël Balbastre\,\orcidlink{0000-0001-8758-9978}}}
\author[1]{\mbox{Gareth Barnes\,\orcidlink{0000-0002-5396-7712}}}
\author[1]{\mbox{Yulia Bezsudnova\,\orcidlink{0000-0003-2443-7082}}}
\author[1]{\mbox{Martina Callaghan\,\orcidlink{0000-0003-0374-1659}}}
\author[1]{\mbox{Barbara Dymerska\,\orcidlink{0000-0001-6339-2169}}}
\author[1]{\mbox{Korbinian Eckstein\,\orcidlink{0000-0002-4538-7072}}}
\author[1]{\mbox{Karl Friston\,\orcidlink{0000-0001-7984-8909}}}
\author[1]{\mbox{Chetan Gohil\,\orcidlink{0000-0002-0888-1207}}}
\author[1,3]{\mbox{Olivia S. Kowalczyk\,\orcidlink{0000-0002-6543-290X}}}
\author[1]{\mbox{Vladimir Litvak\,\orcidlink{0000-0001-8535-7452}}}
\author[1]{\mbox{Alberto Mariola\,\orcidlink{0000-0003-4660-1306}}}
\author[1,4]{\mbox{Johan Medrano\,\orcidlink{0000-0002-7558-2071}}}
\author[5,6]{\mbox{George O'Neill\,\orcidlink{0000-0002-0035-3768}}}
\author[1]{\mbox{Tim M. Tierney\,\orcidlink{0009-0008-7575-679X}}}
\author[1,*]{\mbox{Peter Zeidman\,\orcidlink{0000-0003-3610-6619}}}

\affil[1]{Department of Imaging Neuroscience, UCL Queen Square Institute of Neurology, University College London, London, UK}
\affil[2]{Department of Experimental Psychology, Division of Psychology and Language Sciences, University College London, London, UK}
\affil[3]{Department of Neuroimaging, Institute of Psychiatry, Psychology \& Neuroscience, King's College London}
\affil[4]{Department of Biological Engineering, Massachusetts Institute of Technology, Cambridge, MA, USA}
\affil[5]{Department of Neuroscience, Physiology and Pharmacology, University College London, London, UK}
\affil[6]{FieldLine Medical, Louisville, CO, USA}
\affil[*]{Corresponding author: \href{mailto:peter.zeidman@ucl.ac.uk}{peter.zeidman@ucl.ac.uk}}

\date{30 November 2026}

\hypersetup{%
  pdftitle={SPM 26: Advances in neuroimaging analysis and computational modelling},
  pdfauthor={Pranay S. Yadav, Nicholas A. Alexander, John Ashburner, Yaël Balbastre, Gareth Barnes, Yulia Bezsudnova, Martina Callaghan, Barbara Dymerska, Korbinian Eckstein, Karl Friston, Chetan Gohil, Olivia S. Kowalczyk, Vladimir Litvak, Alberto Mariola, Johan Medrano, George O'Neill, Tim M. Tierney, Peter Zeidman},
}

\begin{document}

\maketitle
\vspace{-2em}

\begin{abstract}
Statistical Parametric Mapping (SPM) is an open-source software package for analysing neuroimaging data and testing hypotheses about the structure and function of the central nervous system. Developed over more than 30 years \autocite{zeidman2025spm}, SPM supports magnetic resonance imaging (MRI), positron emission tomography (PET), electroencephalography (EEG) and magnetoencephalography (MEG), including recordings from optically pumped magnetometers (OPMs). It also provides methods for Bayesian inference and generative modelling of neuronal dynamics and behaviour.

This paper describes SPM~26, released in October 2026. Advances since SPM~25 \autocite{tierney2025spm} include improvements in MRI distortion correction, calibration and interference reduction for OP-MEG, and further developments in M/EEG analysis. Extensions to dynamic causal modelling (DCM) and the dynamic expectation maximisation (DEM) toolbox provide new methods for inference using generative models of brain dynamics, learning and behaviour. We have also expanded numerical regression testing, introduced interoperability with Julia, and improved automated testing of compiled and containerised distributions. Together, these developments extend SPM's analysis and modelling capabilities while helping to maintain the reliability of existing workflows.

\medskip
\noindent{\raggedright\textit{Keywords:} neuroimaging, neuroscience, SPM, MRI, MEG, EEG, PET, OPM, DCM, active inference, generative modelling, Python, Julia, MATLAB\par}
\end{abstract}

\section{Statement of need}\label{statement-of-need}

SPM has played a foundational role in the development of statistical methods for cognitive and clinical neuroimaging, including voxel-wise general linear models \autocite{friston1994statistical}, topological inference using random field theory \autocite{worsley1996unified}, and DCM of interactions between brain regions \autocite{friston2003dynamic}. Building on SPM~25 \autocite{tierney2025spm}, there is a continuing need to extend these capabilities as neuroimaging technologies and computational approaches evolve, while maintaining the reproducibility of existing analyses.

For researchers studying the central nervous system, SPM~26 addresses three areas of need. First, new neuroimaging technologies and experimental paradigms require improved methods for data preprocessing and analysis. For example, OPMs enable MEG recordings during movement \autocite{boto2018moving,mellor2023real}, creating a need for accurate sensor calibration and interference reduction. Second, developments in computational neuroscience call for more expressive generative models and inference methods to investigate neural dynamics, learning and behaviour. Third, increasingly complex analytical workflows require rigorous numerical validation, reproducible software distributions and interoperability with other programming languages.

\section{State of the field}\label{state-of-the-field}

Several open-source packages support neuroimaging research, including FSL \autocite{jenkinson2012fsl}, AFNI \autocite{cox1996afni} and FreeSurfer \autocite{fischl2012freesurfer} for MRI, and FieldTrip \autocite{oostenveld2011fieldtrip}, MNE-Python \autocite{gramfort2013meg}, Brainstorm \autocite{tadel2011brainstorm} and EEGLAB \autocite{delorme2004eeglab} for M/EEG\@. Related packages for computational modelling include TAPAS \autocite{frassle2021tapas} and pymdp \autocite{heins2022pymdp}.

SPM's distinction is its longstanding emphasis on testing hypotheses about the processes underlying observed brain activity through generative modelling and principled statistical inference \autocite{zeidman2025spm}. To this end, it brings together methods for analysing MRI, PET, EEG and MEG data within an extensible framework for Bayesian inference and computational modelling. Continued development within SPM allows new methods to build on these established foundations and become part of existing neuroimaging workflows.

\section{Software design}\label{software-design}

SPM is written primarily in MATLAB (81\% of source code lines, excluding external dependencies), with computationally intensive operations implemented in C. In SPM~26, we have extended its modular system of toolboxes and analysis routines, improved access to scientific software written in other languages, and expanded our testing framework to detect unintended numerical changes between releases.

\subsection{Modular extensions}\label{modular-extensions}

\runin{MRI and statistical inference.} The SCOPE toolbox, introduced in SPM~25 \autocite{tierney2025spm}, corrects geometric distortions in MRI using images acquired with opposite phase-encoding directions \autocite{andersson2003correct}. In SPM~26, we extended SCOPE to incorporate an initial displacement map, either supplied by the user or estimated from phase images using ROMEO phase unwrapping \autocite{dymerska2021romeo}. Distortion correction during fMRI preprocessing can also be performed using a static field map, without modelling motion-related changes in the field.

The DICOM conversion utility now supports three-dimensional MR Spectroscopic Imaging (MRSI) data, preserving spatial orientation in five-dimensional NIfTI images. For statistical inference using random-field theory, we added a function to compute Euler characteristic densities for Z, T, F and chi-squared random fields in arbitrary dimensions \autocite{worsley2004unified}.

\runin{M/EEG.} SPM~26 includes a template-based method for removing deep brain stimulation artefacts from EEG evoked responses \autocite{peeters2023electrophysiologic}. For source-space analysis, we added example pipelines to the DAiSS toolbox for studying heartbeat-evoked potentials \autocite{virjee2026heartbeat} using beamformers \autocite{westner2022unified}. Bayesian spectral decomposition (BSD), previously described in the SPM~25 paper, is now included as a toolbox \autocite{medrano2025bsd}. BSD estimates parametric models of neural power spectra and uses Bayesian model comparison to assess whether particular oscillatory peaks are supported by the data.

\runin{OP-MEG.} Accurate analysis of OPM recordings depends on knowledge of sensor positions, orientations and gains, as well as effective suppression of environmental interference. In SPM~26, we introduced coil-based calibration, in which known magnetic fields generated by external coils are used to estimate sensor geometry and sensitivity \autocite{hill2025determining}. We also added an implementation of signal-space projection \autocite{uusitalo1997signal} that supports arrays with unequal noise variance across channels, as can occur in multi-axis OPM systems. Anatomically derived two-dimensional sensor layouts have also been extended to represent tangential channels \autocite{alexander2025anatomically}.

\runin{Dynamic causal modelling.} Conventional DCMs describe effective connectivity through parameters that are typically assumed to remain constant over the period being modelled. SPM~26 adds demonstrations of time-varying effective connectivity for event-related potentials and cross-spectral densities, using temporal basis functions to represent slow changes in synaptic efficacy \autocite{medrano2024dynamic}. For DCM of event-related potentials, users can now select from SPM's built-in exponential integrators or provide their own integration routines.

\runin{Active inference and behavioural modelling.} We substantially expanded the DEM toolbox \autocite{friston2008dem} with new methods and demonstrations for generative modelling, learning, inference and decision-making. New renormalising generative models and structure-learning methods explore how hierarchical representations can be learned from sensory data, with examples involving images, video and sound \autocite{friston2025pixels}. New methods allow agents to consider sequences of future actions and their expected outcomes when selecting policies for planning problems such as maze navigation and the Tower of Hanoi \autocite{friston2021sophisticated}. Other developments include non-equilibrium steady-state models and methods based on Helmholtz--Hodge decompositions for studying dynamical systems, forecasting and self-organisation \autocite{friston2026free}. We also revised core active inference routines \autocite{friston2017active}, including policy representations, hierarchical model specification and Bayesian model reduction \autocite{friston2017curiosity}.

\subsection{Interoperability and reuse}\label{interoperability-and-reuse}

We have extended SPM's interfaces to other programming languages, allowing researchers to use specialised and computationally optimised methods developed outside MATLAB\@. In SPM~26, we introduced \texttt{spm\_julia}, which enables MATLAB-based workflows to execute code written in Julia \autocite{bezanson2017julia}. The interface manages a local Julia installation and its package dependencies, providing access to Julia methods without requiring users to configure a separate environment. Its first application is ROMEO \autocite{dymerska2021romeo}, a fast and accurate phase-unwrapping method used for field-map estimation in SCOPE, suitable for large-scale fMRI studies. The \texttt{spm-python} interface, introduced in SPM~25 \autocite{tierney2025spm}, is now available through PyPI, allowing SPM to be used from Python-based workflows.

SPM has long used components of FieldTrip for M/EEG data input and forward modelling, drawing on established implementations maintained by the wider research community. In SPM~26, we introduced a continuous integration workflow that tracks FieldTrip's upstream release branch and incorporates updates once tests succeed. This allows SPM to benefit from ongoing improvements to FieldTrip while checking that updates remain compatible with existing SPM functionality.

\subsection{Numerical validation and reproducibility}\label{numerical-validation-and-reproducibility}

Automated testing has expanded in SPM~26, with the number of test cases increasing from 211 to 337. Because changes to numerical routines can alter model predictions and parameter estimates without causing software failures, new regression tests compare numerical outputs against stored reference values to detect unintended changes.

A new DCM test suite includes parameterised tests spanning nine neural mass models and three numerical integration schemes. These tests check each model's stability and steady-state initialisation. They also assess whether models reproduce simulated responses and whether inversion of models from fixed datasets yields estimates that agree with stored reference values within specified tolerances.

Additional regression tests evaluate M/EEG analysis workflows, including a pipeline using the Wakeman and Henson dataset \autocite{wakeman2015multi} that covers preprocessing through source reconstruction. Automated workflows run tests across supported configurations of Linux, macOS and Windows, using MATLAB releases from R2020b onwards. Changes to numerical behaviour and processing defaults that may affect reproducibility are documented in the release notes.

\subsection{Build and distribution}\label{build-and-distribution}

As in SPM~25, we test and distribute SPM~26 in three forms, each supporting GUI and command-line use. The standard MATLAB package runs on personal computers and high-performance computing (HPC) systems but requires a MATLAB licence. Standalone packages provide compiled versions of SPM for Linux, Windows and macOS, including Intel and Apple Silicon architectures, without requiring a MATLAB licence. Container images for Docker, Podman and Singularity provide a further licence-free option for deployment across computing environments. Maintaining these distributions increases build and testing requirements but makes SPM accessible to users with different software and computing resources.

Development takes place publicly on GitHub. Between releases \texttt{25.01.02} and \texttt{26.10.01}, 24 people, six of them from outside the SPM organisation, contributed about 350 commits. SPM is distributed under the GNU General Public License (version 2 or later), with documentation available at \url{https://www.fil.ion.ucl.ac.uk/spm/docs/}.

\section{Research impact statement}\label{research-impact-statement}

SPM is widely used in cognitive, clinical and computational neuroscience. To quantify the research community served by the software, we examined publications reporting use of SPM~25 since its release in January 2025. We identified 76 publications and software records, of which 67 had no authors in common with the SPM development team or the authors of the SPM~25 paper, and 41 were peer-reviewed journal articles (full list available in the \href{https://github.com/spm/spm/blob/spm-release-paper/paper/research_impact_bibliography.md}{research impact bibliography}). These studies illustrate the breadth of SPM's applications, spanning task fMRI \autocite{knobloch2026resolving,memis2026object}, resting-state fMRI \autocite{chuda2026early}, structural MRI \autocite{jiskoot2026automated}, PET \autocite{chiaravalloti2026plasma,li2026total}, DCM \autocite{taniguchi2026task,kvistad2026effects} and functional near-infrared spectroscopy \autocite{levy2026shedding}.

SPM~26 builds on this established research use while extending support for emerging applications. In naturalistic neuroimaging, its OP-MEG developments support studies of brain activity during movement and in participants for whom conventional MEG may be difficult \autocite{hill2019tool,vivekananda2020optically}. At the same time, its developments in DCM and the DEM toolbox aim to improve inference using generative models across a range of applications.

\section*{AI usage disclosure}\label{ai-usage-disclosure}

We used generative AI in two areas. First, Claude (Anthropic; models Opus 4.7, 4.8, 5 and 5.5) assisted with writing code and commit messages for the build, testing and continuous integration infrastructure. All AI-assisted code was reviewed and verified by an SPM developer. Second, we used Claude (Opus 5.5) to help draft the SPM~26 release notes, which were extensively reviewed, edited and verified by the SPM development team before publication.

\section*{Conflict of interest}\label{conflict-of-interest}

GCO is employed by FieldLine Medical (FLM), a company commercialising OP-MEG technology. FLM had no editorial control over the content of this publication.

\section*{Acknowledgements}\label{acknowledgements}

A comprehensive list of SPM authors is in the file \texttt{AUTHORS.txt} supplied with the software. We are also grateful to the IT Team at the UCL Department of Imaging Neuroscience for their ongoing support.

This research was funded in whole, or in part, by the Discovery Research Platform for Naturalistic Neuroimaging funded by the Wellcome [226793/Z/22/Z]. Yael Balbastre is funded by a Royal Society Newton International Fellowship (NIF\textbackslash R1\textbackslash232460). Olivia S. Kowalczyk is supported by the King's Prize Fellowship. Barbara Dymerska is partially funded by the Medical Research Council [UKRI226]. Tim M. Tierney is funded by an Epilepsy Research UK fellowship (FY2101). Peter Zeidman is funded by an MRC Career Development Award [MR/X020274/1].

\printbibliography[title=References]

\end{document}